\documentclass{article}
\usepackage{spconf,amsmath,amssymb,graphicx,subfig,hyperref}

\newcommand{\Hb}{\mathbf{H}_{B}}
\newcommand{\He}{\mathbf{H}_{E}}
\newcommand{\svec}{\mathbf{s}}
\newcommand{\spvec}{\mathbf{s}'}
\newcommand{\yB}{\mathbf{y}_{B}}
\newcommand{\yE}{\mathbf{y}_{E}}
\newcommand{\PhiMat}{\mathbf{\Phi}}
\newcommand{\Pmat}{\mathbf{P}}
\newcommand{\Tmat}{\mathbf{T}}
\newcommand{\IM}{\mathbf{I}_{M}}
\newcommand{\oneM}{\mathbf{1}_{M}}

\title{AN INFORMATION-THEORETIC APPROACH TO CONSTELLATION ROTATION FOR SECURE COMMUNICATION IN MIMO NETWORKS}

\name{\shortstack{
Gaoyuan Zhang$^{1,2,3}$,
Xinyao Tang$^{1,2}$,
Weiguang Wang$^{1,2}$
}}

\address{$^{1}$School of Information Engineering, Henan University of Science and Technology, Luoyang, China\\
$^{2}$Science and Technology Innovation Center of Intelligent System, Longmen Laboratory, Luoyang, China\\
$^{3}$Key Laboratory of Industrial Internet of Things \& Networked Control, China\\
}

\begin{document}
\ninept
\maketitle

\begingroup
\renewcommand{\thefootnote}{}
\footnotetext{This work was supported in part by the Central Plains Talents Plan; in part by the Key Project of Natural Science Foundation of Henan Province under Grant 262300421300.}
\endgroup

\begin{abstract}
Constellation rotation (CR) is a common approach for achieving physical-layer security (PLS), yet existing schemes often rely on empirical rotation rules, pre-shared sequences, or the instantaneous channel state information (CSI) of the passive eavesdropper. From an information-theoretic perspective, this paper develops a CR scheme for multiple-input multiple-output (MIMO) networks, in which the passive eavesdropper may employ an arbitrary number of receive antennas. The main idea is that the data processing involved in CR can be equivalently modeled as a discrete memoryless channel, and we derive the transition probability matrix that ensures zero mutual information between the confidential symbol and encrypted symbol after CR. The corresponding results depict that the transition probability matrix with identical rows can achieve the zero-mutual-information security, and the constellation rotation process is not unique. From a practical implementation perspective, the amplitude and phase of the main channel is selected to determine the rotation index and rotation probability for CR implementation of each confidential symbol. Simulation results show constellation ambiguity at Eve while Bob can reliably recover the confidential symbols.
\end{abstract}


\section{Introduction}
\label{sec:intro}

The broadcast nature of wireless transmission exposes confidential information to passive interception, motivating physical-layer security (PLS) as a complement to conventional cryptography \cite{Illi2024,Khalid2024}. Existing secure-transmission schemes for multiple-input multiple-output (MIMO) systems employ different mechanisms to impair eavesdropping. Recent ICASSP studies optimize movable-antenna positions without Eve's instantaneous channel state information (CSI) \cite{ChengICASSP2025}, design secure analog beamforming with movable antennas \cite{XiongICASSP2025}, exploit aerial-vehicle pose optimization to improve PLS \cite{BonillaICASSP2024}, or construct CSI-free artificial-noise (AN) mechanisms \cite{LiICASSP2023}. Related AN-assisted designs also address reconfigurable-intelligent-surface and radio-frequency impairments, secrecy-outage constraints, cell-free massive MIMO, and statistical CSI uncertainty \cite{Ragheb2024,Hong2024,Park2024,Kong2024}. 

Unlike AN-based methods, constellation rotation (CR) directly randomizes information-bearing symbols, and does not necessarily require additional jamming power or reserved spatial dimensions \cite{Salman2023,HouVTC2023,Hou2025,Tek2026,Wu2026}. In constellation-domain security, finite-alphabet designs optimize transmission according to the legitimate and eavesdropping channels \cite{Bashar2012,WuFinite2024}; pseudo-random or phase-driven CR creates symbol ambiguity through shared rotation information \cite{Ma2010,Chen2016,Lai2017}; and channel-assisted obfuscation uses legitimate-channel characteristics to update constellation mappings \cite{HouVTC2023,Hou2025}. Nevertheless, three limitations motivate this work. Firstly, many CR schemes require full or partial Eve's instantaneous CSI, which is difficult to acquire from a strictly passive eavesdropper. Secondly, interference-based CR methods consume transmit power or spatial degrees of freedom that could otherwise support confidential data. Thirdly, many CR schemes often require pre-shared random sequences, rotation parameters, or synchronization information. Motivated by these limitations, we propose an information-theoretic CR scheme that requires neither Eve's instantaneous CSI nor pre-shared instantaneous rotation information.

The main contributions are summarized as follows. Firstly, we consider a MIMO scenario in which the passive eavesdropper may employ an arbitrary number of receive antennas, while the proposed scheme operates without any prior knowledge of Eve's instantaneous CSI. Secondly, from an information-theoretic perspective, we develop a probability-matrix representation of CR. By viewing CR process as an equivalent discrete memoryless channel and exploiting the data processing inequality, we derive the transition-probability condition under which the original and encrypted symbols become statistically independent. Thirdly, we identify three coupled design degrees of freedom---rotation ratio, rotation index, and rotation probability---and show how legitimate-channel amplitudes and phases realize the minimum-activation design.

\section{System Model}
\label{sec:model}

Consider a time-division-duplex (TDD) MIMO wiretap channel where Alice, Bob, and Eve employ $N_A$, $N_B$, and $N_E$ antennas, respectively. Alice transmits $N_A$ independent confidential symbols $\svec=[s_1,\ldots,s_{N_A}]^T$ from the $M$-ary phase-shift keying ($M$-PSK) alphabet $\mathcal{A}=\{a_1,\ldots,a_M\}$. Let $\boldsymbol{\theta}=[\theta_1,\ldots,\theta_{N_A}]^T$ denotes the symbol-wise rotation angles, where $\theta_k$ is the rotation angle applied to $s_k$ and $j=\sqrt{-1}$. The corresponding diagonal rotation matrix is $\PhiMat(\boldsymbol{\theta})=\mathrm{diag}(e^{j\theta_1},\ldots,e^{j\theta_{N_A}})$, and the encrypted symbol vector is $\spvec=\PhiMat(\boldsymbol{\theta})\svec$. Without loss of generality and for ease of revealing fundamental insights, no precoding is considered. The received vectors at Bob and Eve are
\begin{equation}
\yB=\Hb\spvec+\mathbf n_B,\qquad \yE=\He\spvec+\mathbf n_E,
\label{eq:received}
\end{equation}
where $\Hb\in\mathbb C^{N_B\times N_A}$ and $\He\in\mathbb C^{N_E\times N_A}$ denote the Alice--Bob and Alice--Eve Rayleigh-fading channel matrices, respectively. $\mathbf n_B\in\mathbb C^{N_B\times1}$ and $\mathbf n_E\in\mathbb C^{N_E\times1}$ are the additive white Gaussian noise (AWGN) vectors at Bob and Eve, whose entries are independent zero-mean circularly symmetric complex Gaussian noise samples. Under TDD reciprocity, Alice and Bob obtain consistent legitimate-channel observations within a coherence interval. Eve is passive, and Alice can't acquire the instantaneous $\He$.

\section{Information-Theoretic Analysis of Dynamic CR}
\label{sec:analysis}

\subsection{Zero-mutual-information security criterion}

The information available to Eve is characterized by the \emph{mutual information} (MI) $I(\svec;\yE)$ between the confidential vector $\svec$ and Eve's received vector $\yE$, and our security objective is $I(\svec;\yE)=0$. The processing chain $\svec\rightarrow\spvec\rightarrow\yE$ forms a Markov chain. By the data processing inequality \cite{CoverThomas2006}, $I(\svec;\yE)\le I(\svec;\spvec)$; hence, $I(\svec;\spvec)=0$ is sufficient to guarantee $I(\svec;\yE)=0$. 

Since the confidential symbols are independent and the rotation state associated with each confidential symbol is independently generated, their joint probability mass function (PMF), denoted by $p(\cdot,\cdot)$, factorizes as $p(\svec,\spvec)=\prod_{k=1}^{N_A}p(s_k,s'_k)$, and therefore
\begin{equation}
I(\svec;\spvec)=\sum_{k=1}^{N_A}I(s_k;s'_k).
\label{eq:decomp}
\end{equation}
Thus, $I(s_k;s'_k)=0$ for every $k$ implies $I(\svec;\spvec)=0$; the security design therefore reduces to determining symbol-level transition probabilities that satisfy this condition.

\subsection{Overall transition probability matrix and its zero-mutual-information condition}

For an arbitrary confidential symbol $s_k\in\mathcal A$, let $s'_k\in\mathcal A$ denote its encrypted counterpart after CR. Since the applied rotation state may transform the input constellation point $s_k=a_i$ into a different output point $s'_k=a_j$, define the conditional transition probability $P_{ij}=\Pr(s'_k=a_j\mid s_k=a_i)$ for $i,j=1,\ldots,M$. Accordingly, the complete symbol transformation induced by CR can be modeled by the $M\times M$ row-stochastic matrix $\Pmat=[P_{ij}]_{M\times M}$, referred to as the \emph{overall constellation transition probability matrix}. For a fixed input point $a_i$, the $i$th row of $\Pmat$ specifies the probability distribution of the encrypted symbol over all $M$ constellation points; hence $P_{ij}\ge0$ and $\sum_{j=1}^{M}P_{ij}=1$.

Let $p_i=\Pr(s_k=a_i)>0$ and $p'_j=\Pr(s'_k=a_j)=\sum_{i=1}^{M}p_iP_{ij}$. The MI between confidential symbol  $s_k$ and its encrypted counterpart $s'_k$ is
\begin{equation}
I(s_k;s'_k)=\sum_{i=1}^{M}\sum_{j=1}^{M}p_iP_{ij}
\log_2\frac{P_{ij}}{p'_j}.
\label{eq:mi}
\end{equation}
To derive the row-stochastic matrix $\Pmat$ that minimizes \eqref{eq:mi}, we incorporate the row-normalization constraints into the Lagrangian
\begin{equation}
\mathcal J=I(s_k;s'_k)+\sum_{i=1}^{M}\lambda_i\!\left(1-\sum_{j=1}^{M}P_{ij}\right).
\label{eq:lagrangian}
\end{equation}
where $\mathcal J$ denotes the Lagrangian function and $\lambda_i$ is the Lagrange multiplier associated with the normalization constraint $\sum_{j=1}^{M}P_{ij}=1$ for the $i$th row of $\Pmat$. Since $\partial p'_j/\partial P_{ij}=p_i$, differentiation gives $\partial I(s_k;s'_k)/\partial P_{ij}=p_i\log_2(P_{ij}/p'_j)$. The stationary condition $\partial\mathcal J/\partial P_{ij}=0$ therefore yields $P_{ij}=p'_j2^{\lambda_i/p_i}$. Summing over $j$ and using $\sum_jP_{ij}=\sum_jp'_j=1$ gives $2^{\lambda_i/p_i}=1$, and hence $\lambda_i=0$. Therefore,
\begin{equation}
I(s_k;s'_k)=0
\quad\Longleftrightarrow\quad
P_{ij}=p'_j,\ \forall i,j,
\qquad \Pmat=\oneM\mathbf p'.
\label{eq:Pcommonrow}
\end{equation}
Here, $\oneM$ denotes the $M\times1$ all-ones column vector, while $\mathbf p'=[p'_1,\ldots,p'_M]$ is the common row-probability vector satisfying $p'_j\ge0$ and $\sum_jp'_j=1$. The reverse implication follows directly because substituting $P_{ij}=p'_j$ into \eqref{eq:mi} makes every logarithmic term zero; equivalently, $s_k$ and $s'_k$ are statistically independent. Thus, $I(s_k;s'_k)=0$ is equivalent to the identical-row condition on matrix $\Pmat$. The common row need not be uniform, and $p'_j=1/M$ is only a special case, which will be shown below to correspond to the minimum feasible rotation activation probability.

\subsection{Relation between overall and conditional transition probability matrices}

The identical-row condition specifies the required overall symbol statistics, but it does not yet state how the CR operation realizes them. Let $A_k\in\{0,1\}$ denote the rotation-activation indicator associated with $s_k$: $A_k=1$ means that CR is activated, whereas $A_k=0$ means that the symbol is left unrotated. Define $\Pr(A_k=1)=\gamma$ and $\Pr(A_k=0)=1-\gamma$, where $\gamma$ is the rotation-activation probability, equivalently the \emph{rotation ratio}. Conditioned on $A_k=1$, an applied nonzero rotation may transform $s_k=a_i$ into another constellation point $s'_k=a_j$. We therefore define $T_{ij}=\Pr(s'_k=a_j\mid s_k=a_i,A_k=1)$ for $i,j=1,\ldots,M$. Accordingly, the activated symbol transformation is modeled by the $M\times M$ row-stochastic matrix $\Tmat=[T_{ij}]_{M\times M}$, referred to as the \emph{rotation-conditioned constellation transition probability matrix}. For a fixed input $a_i$, the $i$th row of $\Tmat$ gives the conditional output distribution over the constellation when CR is activated, so $T_{ij}\ge0$ and $\sum_{j=1}^{M}T_{ij}=1$.

When $A_k=0$, the mapping is the identity and the confidential symbol remains at its original constellation point; when $A_k=1$, the mapping follows $\Tmat$. By the law of total probability,
\begin{equation}
P_{ij}=\begin{cases}
1-\gamma+\gamma T_{ii},& i=j,\\
\gamma T_{ij},& i\ne j,
\end{cases}
\qquad
\Pmat=(1-\gamma)\IM+\gamma\Tmat.
\label{eq:PgammaT}
\end{equation}
Here, $\IM$ denotes the $M\times M$ identity matrix. Hence, matrix $\Pmat$ represents the combined effect of the nonactivated identity mapping and the activated constellation remapping described by matrix $\Tmat$. The zero-mutual-information condition is imposed on the overall matrix $\Pmat$, whereas $\gamma$ and $\Tmat$ determine how the required $\Pmat$ is physically synthesized. In particular, $\gamma$ specifies the \emph{rotation ratio}, the nonzero locations of $\Tmat$ specify the admissible \emph{rotation indices}, and the values of $T_{ij}$ specify the \emph{rotation probabilities}. These quantities are coupled through \eqref{eq:PgammaT} and cannot be designed independently.

\subsection{Feasible activation range and minimum rotation ratio}

The feasible rotation-activation range follows directly from the identical-row structure of matrix $\Pmat$. Since the diagonal entries of a secure $\Pmat$ are $p'_1,\ldots,p'_M$, their sum satisfies $\sum_iP_{ii}=\sum_ip'_i=1$. On the other hand, \eqref{eq:PgammaT} gives $\sum_iP_{ii}=M(1-\gamma)+\gamma\sum_iT_{ii}$. Combining these two relations gives $\gamma=(M-1)/(M-\sum_{i=1}^{M}T_{ii})$. Because $T_{ii}\ge0$ and $\gamma$ is a probability, any zero-mutual-information security criterion $I(s_k;s'_k)=0$ must require
\begin{equation}
\frac{M-1}{M}\le\gamma\le1.
\label{eq:range}
\end{equation}
Consequently, $0\le\gamma<(M-1)/M$ is infeasible: no valid row-stochastic $\Tmat$ can synthesize an identical-row $\Pmat$ in this interval.

The lower bound is attained only when $\sum_iT_{ii}=0$, which requires $T_{ii}=0$ for all $i$. At $\gamma=\gamma_{\min}=(M-1)/M$, the diagonal relation becomes $p'_i=P_{ii}=1/M+[(M-1)/M]T_{ii}\ge1/M$. Since $\sum_ip'_i=1$, every inequality must hold with equality, so $p'_i=1/M$ and $T_{ii}=0$. For $i\ne j$, $P_{ij}=\gamma_{\min}T_{ij}=1/M$ then gives $T_{ij}=1/(M-1)$. Therefore, the minimum feasible rotation ratio, denoted by $\gamma_{\min}$, is unique and is given by
\begin{equation}
\begin{aligned}
\gamma_{\min}&=\frac{M-1}{M},\qquad
\Pmat_{\min}=\frac{1}{M}\mathbf 1_{M\times M},\\
T_{ij}&=\begin{cases}
0,& i=j,\\[1mm]
\dfrac{1}{M-1},& i\ne j.
\end{cases}
\end{aligned}
\label{eq:minT}
\end{equation}
where $\mathbf 1_{M\times M}$ denotes the $M\times M$ all-ones matrix and $\Pmat_{\min}$ is the overall transition probability matrix at the minimum feasible rotation ratio. At this boundary, a confidential symbol is unchanged with overall probability $1/M$; when rotation is activated, it must be mapped equiprobably to one of the remaining $M-1$ constellation points. The corresponding minimum \emph{rotation ratio} values are $0.75$, $0.875$, and $0.9375$ for 4-, 8-, and 16-PSK, respectively. Although larger values of $\gamma$ admit other valid $\Tmat$, the remainder of this paper adopts the unique minimum \emph{rotation ratio} solution given in \eqref{eq:minT}.

For QPSK ($M=4$), the minimum \emph{rotation ratio} is $\gamma_{\min}=3/4$. The general result in \eqref{eq:minT} then reduces to
\begin{equation}
\Pmat_{\min}=\frac14
\begin{bmatrix}
1&1&1&1\\
1&1&1&1\\
1&1&1&1\\
1&1&1&1
\end{bmatrix},\qquad
\Tmat=\begin{bmatrix}
0&\frac13&\frac13&\frac13\\
\frac13&0&\frac13&\frac13\\
\frac13&\frac13&0&\frac13\\
\frac13&\frac13&\frac13&0
\end{bmatrix}.
\label{eq:qpskPT}
\end{equation}
It is readily verified that $\Pmat_{\min}=\frac14\mathbf I_4+\frac34\Tmat$. Hence the nonactivated branch contributes the probability of remaining at the original QPSK point, while the activated branch distributes its probability equally among the other three constellation points. After averaging over the two branches, every input symbol produces each of the four output points with probability $1/4$. This finite-alphabet transition law is the QPSK instance used in the constellation results of Section~\ref{sec:results}.

The derivation also identifies three coupled CR quantities: $\gamma$ sets the \emph{rotation ratio}, the nonzero locations of $\Tmat$ specify the admissible \emph{rotation indices}, and $T_{ij}$ gives their \emph{rotation probabilities}. At $\gamma_{\min}$, the diagonal entries of $\Tmat$ vanish and all nonzero rotations are equiprobable; the practical design therefore only needs to generate the activation event and a nonzero rotation index from the legitimate channel.

\section{Legitimate-Channel-Feature Realization}
\label{sec:realization}

The analysis above determines the required statistics but not their instantaneous generation. The minimum solution requires activation with probability $\gamma_{\min}$ and equiprobable selection among the $M-1$ nonzero rotations; we generate these quantities from the legitimate-channel amplitude and phase, respectively. For the $k$th transmitted symbol, select the largest-amplitude coefficient in the $k$th column of $\Hb$,
\begin{equation}
i_k^\star=\arg\max_{1\le i\le N_B}|[\Hb]_{ik}|,\qquad
h_k=[\Hb]_{i_k^\star k}=\rho_ke^{j\psi_k}.
\label{eq:feature}
\end{equation}
Here, $i_k^\star$ is the selected receive-antenna index at Bob for the $k$th transmitted symbol, $h_k$ is the corresponding legitimate-channel coefficient, $\rho_k=|h_k|$ is its amplitude, and $\psi_k=\arg(h_k)$ is its phase. Different columns of $\Hb$ are independent, so the assigned features $\{h_k\}$ are independent across the $N_A$ transmitted symbols. Moreover, amplitude-based selection does not bias the phase: $\psi_k$ remains uniform on $[0,2\pi)$ and independent of $\rho_k$.

For independent and identically distributed (i.i.d.) Rayleigh coefficients with average channel power $\sigma_h^2$, the selected amplitude has cumulative distribution function (CDF) $F_\rho(r)=(1-e^{-r^2/\sigma_h^2})^{N_B}$ for amplitude value $r\ge0$. The probability-integral transform $U_k=F_\rho(\rho_k)$ is therefore a normalized amplitude feature uniformly distributed on $[0,1)$. The activation rule
\begin{equation}
A_k=\begin{cases}0,&0\le U_k<1/M,\\1,&1/M\le U_k<1\end{cases}
\label{eq:activation}
\end{equation}
then satisfies $\Pr(A_k=1)=(M-1)/M=\gamma_{\min}$. Importantly, the activation states associated with different transmitted symbols are generated independently; the instantaneous number of rotated symbols is random rather than artificially fixed.

When $A_k=1$, the phase interval $[0,2\pi)$ is divided into $M-1$ equal regions and mapped to the $M-1$ nonzero cyclic rotations,
\begin{equation}
\theta_k=\frac{2\pi}{M}\left(\left\lfloor\frac{(M-1)\psi_k}{2\pi}\right\rfloor+1\right),
\label{eq:phase}
\end{equation}
where $\lfloor\cdot\rfloor$ denotes the floor operator, whereas $\theta_k=0$ for $A_k=0$. Uniform $\psi_k$ gives each nonzero rotation conditional probability $1/(M-1)$, exactly reproducing \eqref{eq:minT}. Thus the theoretical chain is closed: the zero-information condition determines identical rows of $\Pmat$; the activation decomposition links $\Pmat$ to $(\gamma,\Tmat)$; the minimum boundary uniquely fixes their required statistics; and the amplitude/phase features of $\Hb$ generate those statistics without an external random sequence. TDD reciprocity enables Bob to reconstruct $\PhiMat(\boldsymbol\theta)$ locally, while Eve cannot determine its instantaneous realization from $\He$ alone.

For quadrature phase-shift keying (QPSK), $\gamma_{\min}=3/4$. An activated confidential symbol uses rotations $\pi/2$, $\pi$, and $3\pi/2$ with conditional probability $1/3$ each. Therefore, for every original QPSK point, $P_{ii}=1/4$ and $P_{ij}=1/4$ for $i\ne j$, so every row of $\Pmat$ is $[1/4,1/4,1/4,1/4]$. This directly verifies that the practical channel-feature mapping realizes the theoretical zero-mutual-information transition matrix. As a concrete realization, consider $\svec=[1,j,-1,-j]^T$ with $(U_1,U_2,U_3,U_4)=(0.82,0.14,0.47,0.95)$. Equation \eqref{eq:activation} gives $(A_1,A_2,A_3,A_4)=(1,0,1,1)$. For phases $(\psi_1,\psi_2,\psi_3,\psi_4)=(\pi/3,\pi/2,\pi,5\pi/3)$, the phase rule gives $(\theta_1,\theta_2,\theta_3,\theta_4)=(\pi/2,0,\pi,3\pi/2)$ and hence $\spvec=[j,j,1,-1]^T$. Three symbols happen to be activated in this realization, but the number is random; in general it follows a binomial law with mean $N_A\gamma_{\min}$. Fixing exactly $N_A\gamma_{\min}$ activated symbols would instead couple the symbol-wise activation events and violate the independent symbol-channel model used in \eqref{eq:decomp}.

\begin{figure*}[!t]
\centering
\subfloat[00]{
\includegraphics[width=0.22\textwidth,trim=4pt 5pt 4pt 4pt,clip]{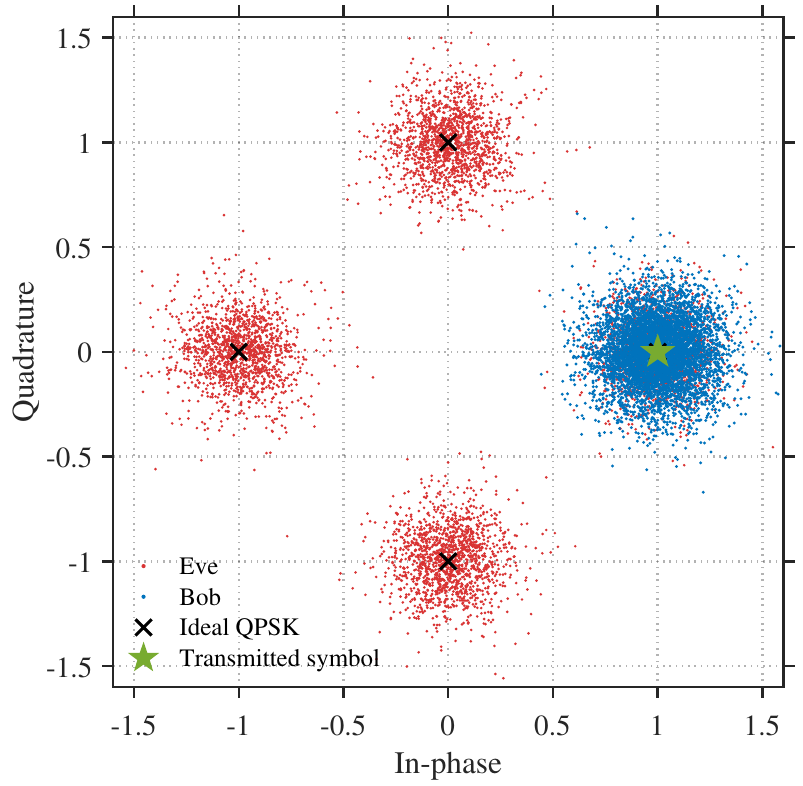}
}
\hfill
\subfloat[01]{
\includegraphics[width=0.22\textwidth,trim=4pt 5pt 4pt 4pt,clip]{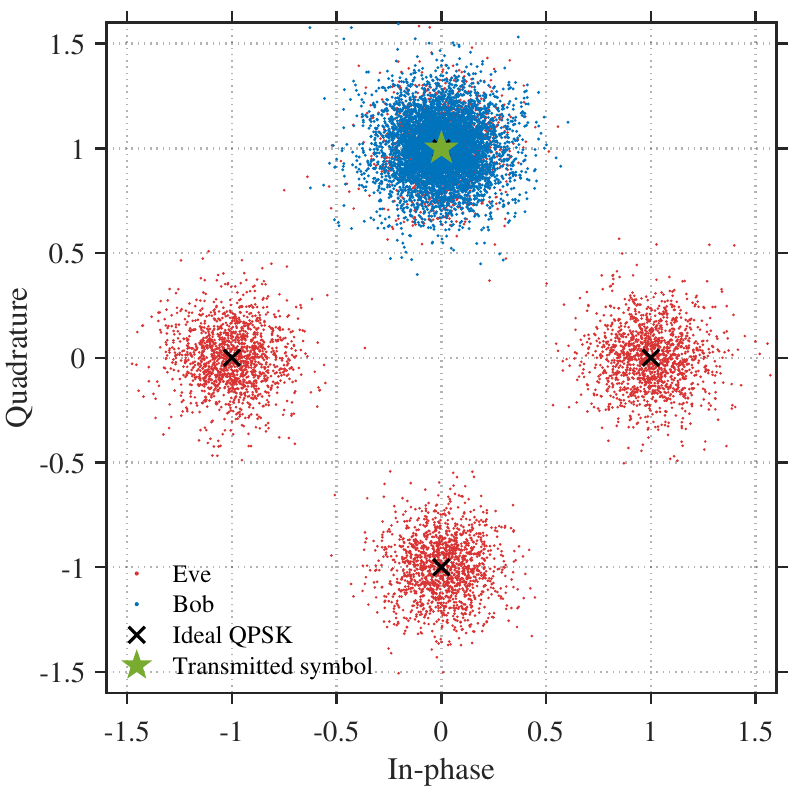}
}
\hfill
\subfloat[10]{
\includegraphics[width=0.22\textwidth,trim=4pt 5pt 4pt 4pt,clip]{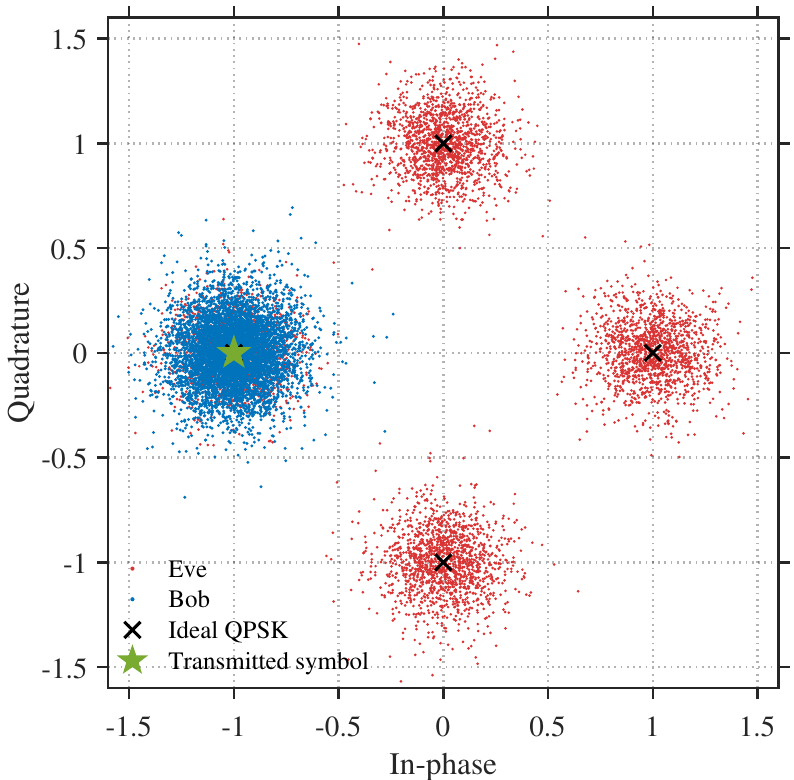}
}
\hfill
\subfloat[11]{
\includegraphics[width=0.22\textwidth,trim=4pt 5pt 4pt 4pt,clip]{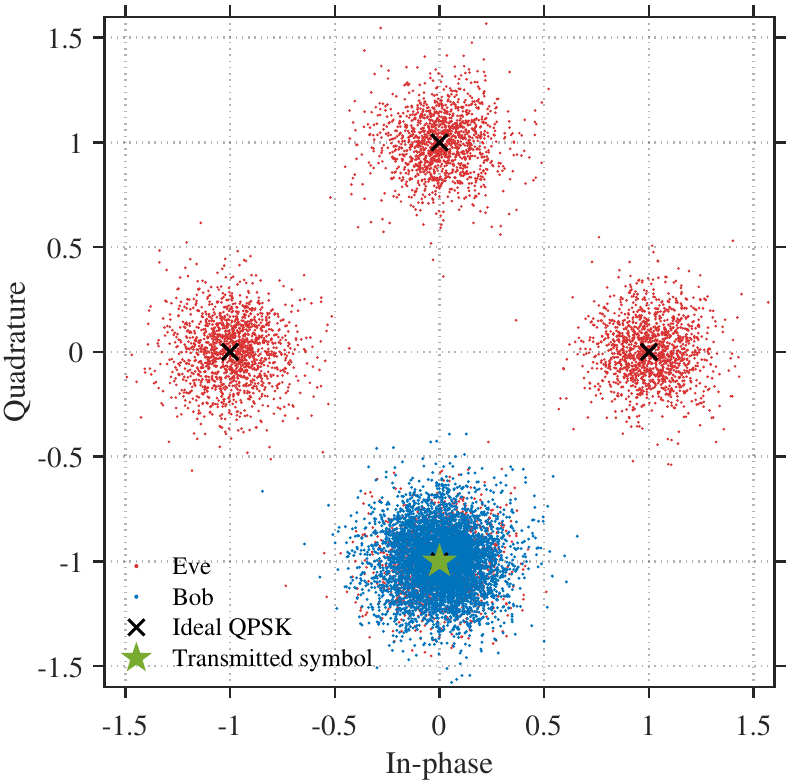}
}
\caption{Constellation observations at Eve and Bob for four separately
transmitted QPSK symbols: (a) 00, (b) 01, (c) 10, and (d) 11.}
\label{figxzt}
\end{figure*}
\section{Simulation Results}
\label{sec:results}

Monte Carlo simulations use independent Rayleigh channels and maximum-likelihood (ML) detection. Unless otherwise specified, $N_A=4$ and $N_B=N_E=8$. Bob reconstructs the instantaneous rotation from $\Hb$, whereas Eve knows its own channel but not the legitimate-channel-derived rotation state. The constellation, mutual-information, and BER results examine the symbol-domain transition behavior, the theoretical activation boundary, and the legitimate/eavesdropping detection performance, respectively.

At the minimum boundary, the QPSK transition law predicts that a fixed original symbol should appear at Eve as all four constellation points with equal long-term probability, whereas Bob should recover only the original point after inverse rotation. Fig.~\ref{figxzt} visualizes this effect for the four QPSK inputs. Eve's equalized observations form four clusters because the instantaneous rotation is unknown, while Bob's compensated observations concentrate around the corresponding original symbol. This constellation-domain result is the direct observable consequence of the uniform identical-row matrix derived in \eqref{eq:minT}.

\begin{figure}[t]
    \centering
    \includegraphics[width=1\linewidth,trim=3pt 5pt 20pt 8pt,clip]{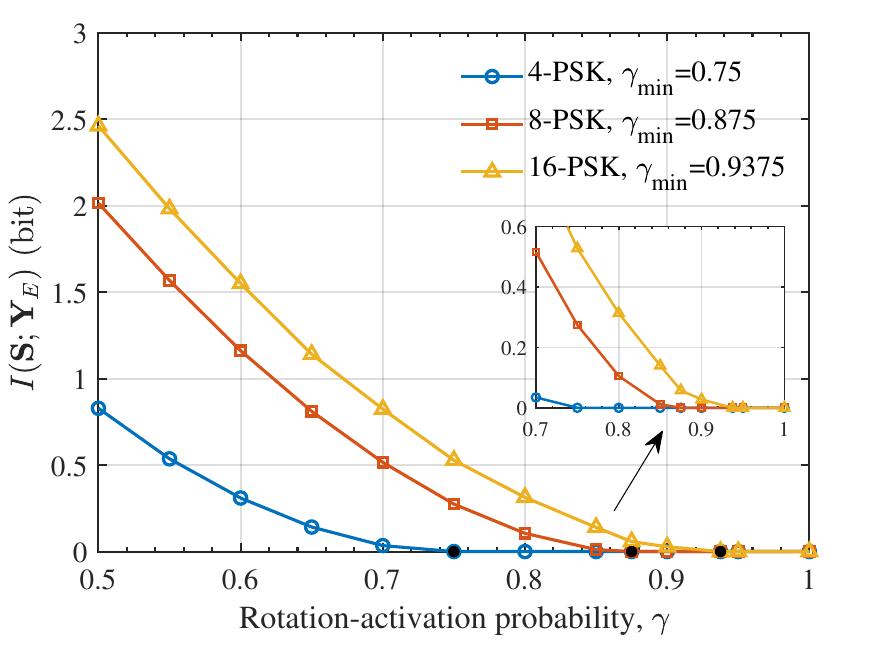}
    \caption{Estimated mutual information versus rotation-activation probability for different $M$-PSK orders ($N_A=4$, $N_E=8$).}
    \label{fig:mi}
\end{figure}

Fig.~\ref{fig:mi} further verifies the theoretical activation threshold for 4-, 8-, and 16-PSK. The mutual information remains positive below the corresponding $\gamma_{\min}$ because no valid $\Tmat$ can make $\Pmat$ satisfy the identical-row condition. At $\gamma_{\min}=0.75$, $0.875$, and $0.9375$, respectively, the curves approach zero, in agreement with \eqref{eq:minT}. The result therefore verifies the feasibility boundary imposed by $\Pmat$, $\gamma$, and $\Tmat$, rather than merely an empirical bit-error-rate trend.

\begin{figure}[!t]
    \centering
    \includegraphics[width=1\linewidth,trim=2pt 5pt 20pt 8pt,clip]{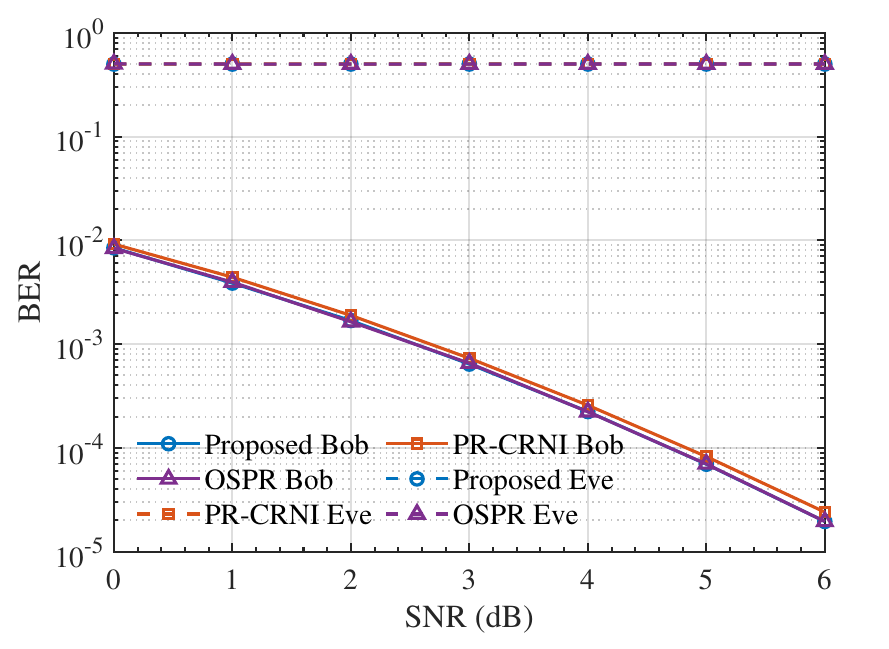}
    \caption{BER performance comparison of the proposed scheme, PR-CRNI, and OSPR.}
    \label{fig11}
\end{figure}

Fig.~\ref{fig11} compares the bit error rate (BER) performance of the proposed scheme with pseudo-random constellation rotation with noise insertion (PR-CRNI) \cite{Ma2010} and original-symbol phase rotation (OSPR) \cite{Chen2016} versus the transmitted signal-to-noise ratio (SNR). For the proposed scheme, the minimum rotation-activation probability $\gamma=\gamma_{\min}=3/4$ is adopted. Bob's BER decreases rapidly with increasing SNR for all three schemes, indicating reliable reception. Meanwhile, Eve's BER under the proposed scheme remains close to the random-guessing level even at the minimum feasible activation probability. This confirms that the transition design can preserve strong detection ambiguity at Eve while limiting the average number of activated rotations. Unlike PR-CRNI, the proposed scheme introduces no artificial-noise power, and unlike OSPR, it does not require pre-shared instantaneous rotation information.

\section{Conclusion}

This work establishes an information-theoretic framework for dynamic CR, showing that physical-layer secrecy can be designed through the statistical transition behavior of constellation symbols rather than a specific deterministic rotation rule. The transition-matrix formulation provides a general connection between secrecy requirements and realizable constellation transformations, and may be extended to other probabilistic symbol-domain protection mechanisms. It also offers additional flexibility for balancing secrecy, rotation overhead, and legitimate-link reliability under different system constraints. Future work will consider robust probability-matrix design under channel-estimation and reciprocity errors, adaptive strategies for higher-order constellations, extensions to correlated and multiuser MIMO channels, and experimental validation under practical propagation and hardware impairments. Another promising direction is the joint optimization of transition probabilities, transmission resources, and quality-of-service requirements for more general secure wireless networks.

\end{document}